\pdfoutput=1
\documentclass[
aps,
prapplied,
reprint,
superscriptaddress,
amsmath,amssymb,
floatfix,
]{revtex4-2}

\usepackage[utf8]{inputenc}
\usepackage[T1]{fontenc}
\usepackage{graphicx}
\usepackage{dcolumn}
\usepackage{bm}
\usepackage{makecell,multirow,array}
\usepackage{amsthm,physics}
\usepackage{xcolor}
\usepackage{enumitem}
\usepackage{appendix}
\usepackage{placeins}
\usepackage{mathtools}
\usepackage{booktabs}
\usepackage{url}
\usepackage{dsfont}
\usepackage[normalem]{ulem}
\usepackage{diagbox}
\usepackage{hhline}
\usepackage{colortbl}
\usepackage{tikz}
\usetikzlibrary{positioning,shadows,arrows,calc,shapes,decorations.pathreplacing,matrix,shapes.geometric,patterns,decorations.markings,math}

\definecolor{soothingblue}{RGB}{204,229,255}
\definecolor{soothingred}{rgb}{1, 0.6, 0.6}
\definecolor{soothinggreen}{RGB}{180,255,180}
\definecolor{darkerred}{rgb}{0.6,0,0.15}
\definecolor{darkerblue}{rgb}{0.2,0.2,0.7}
\definecolor{darkergreen}{rgb}{0.2,0.6,0.15}

\makeatletter
\newcommand{\setCustomStrut}{%
  \setbox\@arstrutbox=\hbox{\vrule height 3.3ex depth 1.7ex width 0pt}%
}
\makeatother

\usepackage[colorlinks=true,linkcolor=darkerblue,citecolor=darkerblue,urlcolor=darkerblue]{hyperref}

\begin{document}

\title{Generalized Bicycle Codes and Logical Gates on Spin-Qubit Railways}

\author{Arun John {Moncy}}
\affiliation{Donostia International Physics Center, 20018 San Sebastian, Spain.}
\affiliation{Department of Basic Sciences, Tecnun - University of Navarra, 20018 San Sebastian, Spain.}
\author{Reza Dastbasteh}
\affiliation{Department of Basic Sciences, Tecnun - University of Navarra, 20018 San Sebastian, Spain.}
\author{Josu {Etxezarreta Martinez}}
\affiliation{Department of Basic Sciences, Tecnun - University of Navarra, 20018 San Sebastian, Spain.}
\author{Ruben M. Otxoa}
\affiliation{Hitachi Cambridge Laboratory, J. J. Thomson Avenue, Cambridge, CB3 0HE, United Kingdom.}

\begin{abstract}
 Generalized Bicycle (GB) codes yield sparse quantum low-density parity-check (QLDPC) codes when defined by low-weight circulant polynomials. Their connectivity-4 instances encode two logical qubits per $[[2n,2,d]]$ block with weight-four stabilizers---a structure especially attractive for CMOS-compatible semiconductor quantum dot architectures. 
 Simultaneously, however, their practical implementation on hardware-constrained platforms such as the bilinear $2\times N$ spin-qubit railway---where connectivity is limited to short-range nearest-neighbor exchange and coherent electron shuttling---has not been fully characterized. Here, we present a systematic mapping of connectivity-4 GB codes to bilinear ($2\times N$) and trilinear ($3\times N$) spin-qubit railways. 
We obtain cyclic shuttling schedules for syndrome extraction and show how hook errors can be suppressed by enforcing a left-to-right entanglement order, halving the $\mathcal{O}(d^2)$ transport trajectory on the parallel $3\times N$ array. 
We then extend the mapping to the Clifford-deformed
non-CSS XXZZ variant, which exploits the dominant phase-flip bias to achieve higher thresholds and halves the Megaquop physical-qubit footprint per logical qubit relative to rotated surface codes. 
Finally, we embed the logical Pauli operators and derive architectural protocols for fault-tolerant logical CNOT and global Hadamard gates via transversal single-qubit operations and data-qubit permutations, analytically quantifying their exchange-SWAP overhead on the architecture.
 \end{abstract}

\maketitle

The path toward fault-tolerant quantum computation with semiconductor spin qubits is
 currently shaped by the constraints of the underlying hardware. Silicon and germanium quantum dot arrays offer outstanding coherence times and compatibility with industrial CMOS fabrication \cite{Burkard2023, Noiri2022, Vandersypen2017,Veldhorst2017_CMOSarchitecture, li2018crossbar, imec2024industrial}, yet the dense wiring required for a two-dimensional qubit grid creates a severe ``fan-out'' bottleneck that limits scalability \cite{franke2019rent, Mohiyaddin2021bilinear}, motivating sparse and shuttling-coupled CMOS layouts~\cite{gonzalez2021scaling, BoterEtAl2022Spiderweb, patomaki2023pipeline, Xue2024qubus}. A practical compromise that has gained considerable attraction recently is the \textit{bilinear} or $2\times N$ railway architecture \cite{Siegel2024Towards, kunne2023spinbus, Paraskevopoulos2025multipartite, Moncy2026railway}, in which two parallel rows of qubits are connected by  short-range exchange-based interactions and long-range  interactions are mediated via electron shuttling. Shuttling has been demonstrated experimentally across silicon\cite{mills2019shuttling, yoneda2021coherent, desmet2024high} and germanium quantum dots \cite{vanRiggelen_spinHex}.  Single-qubit transport fidelities exceeding $99.9\%$ have been demonstrated \cite{desmet2024high, Nakajima2022twoqubit}. Beyond the bilinear  layout, three-row \emph{tri-linear} architectures have also been proposed as a natural extension offering additional routing flexibility \cite{li2025trilinear}.
A key question is which quantum error-correcting codes are best suited to such
restricted connectivity. The surface code \cite{fowler2012surface} and its XZZX variant \cite{bonilla2021xzzx} are natural candidates owing to their planar, nearest-neighbour structure, and their performance on bilinear and shuttle-bus arrays has been studied extensively \cite{Siegel2024Towards, Moncy2026railway, Escofet2025Quantum, Yenilen2025performance, Chen2026shuttlebuses, Eggerickx2026damage}. However, surface codes encode only a single logical qubit per code block, which places a heavy overhead on the number of physical qubits needed to execute a logical operation.
Quantum low-density parity-check (QLDPC) codes offer a more favourable
encoding rate, and two-block circulant \emph{Generalized Bicycle} (GB) codes~\cite{MacKay2004sparse, Panteleev2021degenerate, Wang2022distance} enter this sparse class whenever their defining polynomials $a(x)$ and $b(x)$ over $\mathbb{F}_2[x]/\langle x^n-1\rangle$ have bounded weight, encoding $k \geq 2$ logical qubits per block. In particular, weight-two polynomials yield a connectivity-4 subfamily with check weight four, $k=2$ logical qubits per block, and code distance scaling as $\mathcal{O}(\sqrt{n})$~\cite{Wang2022distance, Dastbasteh2025generalized, Rabeti2026univariate}. Recent work has established tight distance bounds \cite{Wang2022distance,Dastbasteh2025generalized, Rabeti2026univariate}, and circuits that preserve the full code distance against mid-cycle hook errors provided each check ancilla entangles with the four data qubits \cite{Dastbasteh2025generalized}. 
Local Clifford deformations of topological codes~\cite{Tuckett2018ultrahigh, Tuckett2019tailoring, bonilla2021xzzx, Xu2023tailored, Huang2023tailoring, Dua2024clifford} and general bias-tailored QLDPC constructions~\cite{Roffe2023bias, Hetenyi2024tailoring, Dastbasteh2025generalized} are especially attractive for spin-qubit platforms where non-relativistic hyperfine and charge-noise fluctuations during static idling and exchange gates ($T_2^* \ll T_1$), relativistic spin-orbit coupling, and transport-induced phase fluctuations during coherent shuttling combine to produce a predominantly phase-flip noise channel~\cite{Burkard2023, Bosco2023_shuttlingSOC, Ademi2025_shuttling, Roffe2023bias, Etxezarreta2026leveraging, otxoa2025spinhex, Moncy2026railway}. 
Mapping GB codes to a restricted geometry of $2\times N$ railway is far from  straightforward. 
Indeed, Siegel \textit{et al.}~\cite{Siegel2024Towards} proposed a  shuttling framework applicable in principle to arbitrary stabilizer and QLDPC codes on a $2 \times N$ array (benchmarked concretely on the surface code), yet did not formulate a circulant-tailored schedule for connectivity-4 GB codes that enforces hook-error-suppression.
Subsequent works have examined CSS and XZZX surface-code thresholds and Megaquop footprints under biased check-qubit shuttling on spin-qubit railways~\cite{Moncy2026railway}, near-term conveyor-shuttling embeddings of small QLDPC codes under coherent correlated noise~\cite{Tang2026correlated}, whereas Chadwick \textit{et al.} have also proposed  an efficient scheduling framework for a spin-qubit chip with coherent shuttling \cite{Chadwick2025_SNAQ}, recently extended to tileable QLDPC scheduling, routing, and depth-optimal parity-check circuits on silicon spin qubits~\cite{Chadwick2026CAbLECAR, IncertiMedici2026routing, Nguyen2026disassembling}. 
Despite this progress, a detailed treatment of the GB code embedding in restricted geometries and in particular logical gates among encoded logical qubits remains absent in the literature. 
In this work, we present a systematic mapping  of connectivity-four GB codes with parameters $[[2n,2,d]]$ to $2\times N$ spin-qubit railway, exploiting the cyclic structure of the code's parity check matrices and a shuttling schedule that respects the topological and hardware restrictions. 
Our results cover the CSS embedding, its XXZZ extension, and the construction of logical Pauli operators together with a hardware-native route to the logical gates via data-qubit permutation. Simultaneously, however, because serializing both circulant check sectors along a single shared ancilla track imposes a quadratic, $\mathcal{O}(d^2)$ transport and idling overhead per round, we further propose a trilinear ($3\times N$) spin-qubit railway in which stationary data qubits occupy an unmeasured central rail flanked by two dedicated outer check tracks halving the shuttling trajectory per round, suppressing transport-induced error floors, and halving the Megaquop footprint per logical qubit relative to rotated surface codes~\cite{Moncy2026railway}.

The paper is organized as follows: Section~\ref{sec:gb} introduces the GB code family, covering the odd-distance regime. 
Section~\ref{sec:mapping} introduces the $2\times N$ mapping, its parallel $3\times N$ extension, and the corresponding shuttling protocol for the CSS and XXZZ codes. Section~\ref{sec:logicals} constructs the logical operators and establishes the  logical CNOT and logical Hadamard through permutation. 
Section~\ref{sec:sim} details the noise model used for the circuit level simulation and performance analysis of the codes.
Section~\ref{sec:results} reports the results of the simulation and Section~\ref{sec:conclusion} concludes with a summary of our main findings and an outlook toward multi-rail and sparse two-dimensional spin-qubit architectures.
\section{Generalized Bicycle Codes over odd distance}\label{sec:gb}
Generalized Bicycle (GB) codes are quantum codes constructed from
two circulant matrices defined over the polynomial ring $\mathbb{F}_2[x]/\langle x^n-1\rangle$. A GB code with polynomials $a(x)$ and $b(x)$ has parameters $[[2n,\,k,\,d]]$, where the number of logical qubits $k$ equals $2 \times (n-$ dimension of the cyclic code generated by $a(x)$ and $b(x))$ \cite{Panteleev2021degenerate, Wang2022distance} and the distance $d$ is determined by the minimum weight of a logical representative that cannot be decomposed as a product of stabilizers \cite{Gottesman1997stabilizer}.
In this work we focus on the \emph{connectivity-4} subfamily introduced by Dastbasteh \textit{et al.} \cite{Dastbasteh2025generalized}, in which
\begin{equation}\label{eq:polynomials}
  a(x)=1+x, \qquad b(x)=1+x^d,
\end{equation}
with odd $d$ playing the role of the code distance. For this family, the circulant block length is given by $n = (d^2+1)/2$, yielding a total physical data qubit count of $N_{\text{data}} = 2n = d^2+1$~\cite{Dastbasteh2025generalized}. All polynomial exponents and qubit indices are evaluated modulo $n$.
A connectivity-$4$ GB code with parameters $[[2n,2,d]]$ can be described by two $n\times n$ circulant matrices, $G_{a(x)}$ and $G_{b(x)}$, corresponding to the two polynomials $a(x)=1+x$ and $b(x)=1+x^d$ belonging to $\mathbb{F}_2[x]/\langle x^n-1 \rangle$ \cite{Dastbasteh2025generalized}. In particular, the stabilizers of the CSS GB code are given by the parity-check matrix
\[H= \begin{bmatrix} H_1&0\\0&H_2 \end{bmatrix}, \]
with $H_1$ and $H_2$ corresponding to the $X$-type and $Z$-type stabilizers, respectively, where
\[H_1 = [G_{a(x)}\mid G_{b(x)}] \quad \text{and} \quad H_2=[G_{b(x^{-1})}\mid G_{a(x^{-1})}].\]
Each row (stabilizer) of $H_1$ and $H_2$ is represented by a polynomial 2-\textit{tuple} generated from $(a(x),b(x))$ and $(b(x^{-1}),a(x^{-1}))$, respectively. More specifically, the $i$-th row of $H_1$ is represented by $x^i(a(x),b(x))$, and the $j$-th row of $H_2$ is represented by $x^j(b(x^{-1}),a(x^{-1})) = x^j(1+x^{-d}, 1+x^{-1})$ for each $i,j \in \{0,1,\ldots,n-1\}$.
\begin{figure*}[!tp]
    \centering
    \includegraphics[scale=0.815]{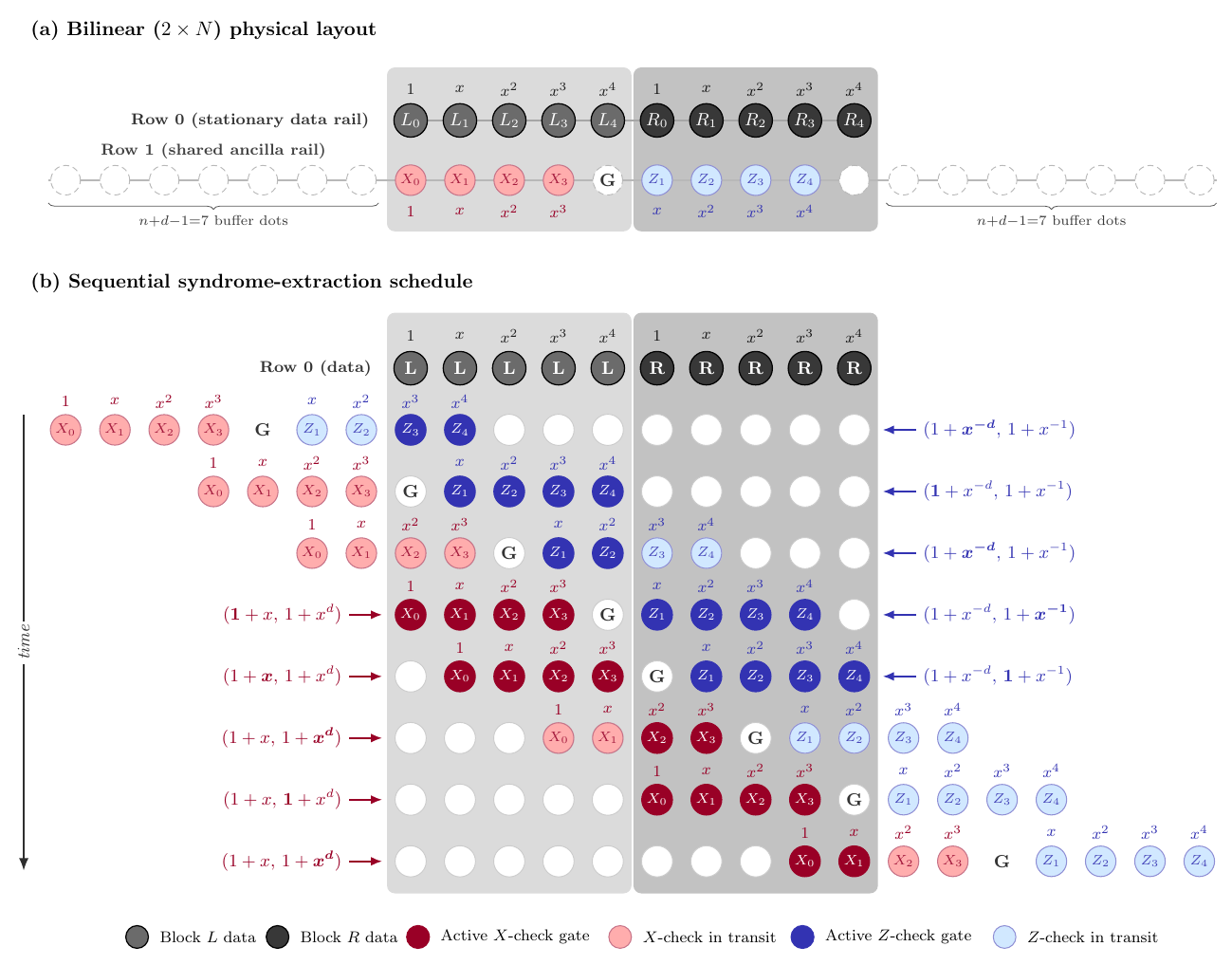}%
    \caption[Mapping of the {[[10,2,3]]} GB code onto a 2xN spin-qubit railway]{%
      Mapping of the $[[10,2,3]]$ GB code (odd $d=3$, $n=5$) onto a bilinear ($2\times N$) spin-qubit railway and its sequential syndrome-extraction schedule.
      \textit{(a)~Physical layout:} The $2n=10$ stationary data qubits ($L_0\text{--}L_4$ and $R_0\text{--}R_4$) occupy the upper rail (Row~0), while the $2(n-1)=8$ check ancillae ($A_0^X\text{--}A_3^X$ from $H_1$ and $A_1^Z\text{--}A_4^Z$ from $H_2$, separated by a single empty gap dot $G$) share the lower shuttle rail (Row~1), requiring $n+d-1=7$ lateral buffer dots per side ($N=24$ total columns).
      \textit{(b)~Sequential schedule:} Within each syndrome round, the ancilla train sweeps left-to-right across $N_{\mathrm{sh}}^{(2\times N)} = 2n+2d+1 = 17$ shuttling steps along Row~1 to collect parity checks via vertical entangling gates.
      Strict left-to-right entanglement ordering suppresses hook errors by preventing any single ancilla fault from propagating into a distance-reducing weight-two data error~\cite{Dastbasteh2025generalized}.
      Entanglement instances $1$--$3$ and $6$--$8$ involve exclusively $Z$-check and $X$-check gates, respectively, whereas instances $4$ and $5$ execute simultaneous $X$-check and $Z$-check gates across blocks $L$ and $R$.%
    }
    \label{fig:trainschedule}
\end{figure*}
\section{Mapping and Shuttling}\label{sec:mapping}
\subsection{Physical layout embedding}\label{sec:layout}
The $2\times N$ spin-qubit railway is an array of quantum dots arranged in two parallel rows of $N$ columns, whose static spatial arrangement (prior to any time-dependent shuttling) is depicted in Fig.~\ref{fig:trainschedule}(a). 
The upper row (Row~0, hereafter the \emph{data row}) houses all $2n$ stationary data qubits within columns $0,\ldots,2n-1$ (the static $2n$-column \emph{home region}), while the lower row (Row~1, the \emph{ancilla row}) serves as the shuttle track along which ancilla qubits travel to perform syndrome measurements. 
Entangling operations are restricted to sites in the same column but opposite rows, hence no intra-row two-qubit gates are allowed.
\paragraph{Data qubit labeling.} We label each data qubit by a pair $(b,i)$ with block index $b\in\{L,R\}$ and qubit index $i$. In the physical layout, block~$L$ occupies qubit positions $0,\ldots,n-1$ and block~$R$ occupies positions $n,\ldots,2n-1$.
They are placed in the data row at consecutive columns $0,1,\ldots,2n-1$, with  $(L,j)$ at column $j$ and $(R,j)$ at column $n+j$ for $j\in\mathbb{Z}_n$ [upper rail in Fig.~\ref{fig:trainschedule}(a)].
\paragraph{Check qubit labeling.} We index the $X$ and $Z$ check qubits by the cyclic shift $i\in\{0,\ldots,n-1\}$ associated with the $i$-th row $x^i(a(x),b(x))$ of $H_1$ and $x^i(b(x^{-1}),a(x^{-1}))$ of $H_2$, respectively.
The $i$-th $X$ check qubit entangles with data qubits $x^i(1+x,1+x^d)$, namely $(L,i)$, $(L,i+1 \pmod n)$, $(R,i)$, and $(R,i+d \pmod n)$.
The $i$-th $Z$ check qubit entangles with data qubits $x^i(1+x^{-d},1+x^{-1})$, namely $(L,i)$, $(L,(n-d+i) \pmod n)$, $(R,i)$, and $(R,(n-1+i) \pmod n)$.
 
Each stabilizer matrix $H_1$ ($X$-type) and $H_2$ ($Z$-type) is an $n\times 2n$ circulant block matrix, giving $2n$  parity-check rows in $H$ ($n$ in $H_1$ and $n$ in $H_2$).
Because $\gcd(a(x),b(x),x^n-1) = 1+x$ has degree $1$ for the odd-$d$ family, the sum of all $n$ rows in $H_1$ vanishes over $\mathbb{F}_2$ (and likewise in $H_2$), so each matrix has $\mathbb{F}_2$-rank $n-1$ and exactly one row from $H_1$ and one from $H_2$ are linearly dependent on the remaining rows. Denoting by $A_i^X$ and $A_j^Z$ the physical check ancillae associated with row $i$ of $H_1$ and row $j$ of $H_2$, we discard row $n-1$ of $H_1$ and row $0$ of $H_2$, retaining $n-1$ independent $X$-type ancillae $\{A_0^X,\ldots,A_{n-2}^X\}$ and $n-1$ independent $Z$-type ancillae $\{A_1^Z,\ldots,A_{n-1}^Z\}$--that is, $(n-1)+(n-1)=2(n-1)$ physical check ancillae in total across the entire code block. 
The retained $2 \times (n-1)$ check qubits are mapped onto the ancilla row (Row~1) of the $2\times N$ railway such that the check qubits corresponding to $H_1$ and those corresponding to $H_2$ are separated by an empty dot between them. 
Within each sub-block, the check qubits are ordered according to their row indices in matrices $H_1$ and $H_2$. 

An example of a $[[10,2,3]]$ GB code ($d=3$, $n=5$) mapped to a $2\times N$ railway is shown statically in Fig.~\ref{fig:trainschedule}(a), and the corresponding $5\times 10$ stabilizer matrices $H_1$ and $H_2$ can be written as
\[
H_1 = 
\begin{bmatrix} 
1&1&0&0&0&1&0&0&1&0\\
0&1&1&0&0&0&1&0&0&1\\
0&0&1&1&0&1&0&1&0&0\\
0&0&0&1&1&0&1&0&1&0\\
1&0&0&0&1&0&0&1&0&1
\end{bmatrix}
\]
\[
H_2 = 
\begin{bmatrix} 
1&0&1&0&0&1&0&0&0&1\\
0&1&0&1&0&1&1&0&0&0\\
0&0&1&0&1&0&1&1&0&0\\
1&0&0&1&0&0&0&1&1&0\\
0&1&0&0&1&0&0&0&1&1
\end{bmatrix}
\]
where discarding the redundant bottom row of $H_1$ (row~$4$) and top row of $H_2$ (row~$0$) leaves the $2(n-1)=8$ physical check ancillae $\{A_0^X, A_1^X, A_2^X, A_3^X\}$ and $\{A_1^Z, A_2^Z, A_3^Z, A_4^Z\}$ displayed on Row~1 of Fig.~\ref{fig:trainschedule}(a).
In Row~1 (the ancilla row of the $2\times N$ railway), the ancillae are placed in two contiguous sub-blocks separated by an empty site $G$:
\begin{equation}\label{eq:ancilla_layout}
  \underbrace{A_0^X,\ldots,A_{n-2}^X}_{n-1\text{ sites}} ,\;
  G,\;
  \underbrace{A_1^Z,\ldots,A_{n-1}^Z}_{n-1\text{ sites}} ,\;
\end{equation}
occupying columns $0$ through $2n-2$ of the ancilla row, with $A_j^X$ at column $j$, $G$ at column $n-1$, and $A_{j+1}^Z$ at column $n+j$ for $j\in\{0,\ldots,n-2\}$, flanked by $n+d-1$ auxiliary buffer dots on each side to yield $N = 4n+2d-2$ columns in total, or $N=24$ for $[[10,2,3]]$ as shown in Fig.~\ref{fig:trainschedule}(a). The site $G$ is the only unoccupied dot in the static ancilla row and it acts as the gap between the two sub-blocks. All spin-qubit shuttling is strictly horizontal (along the row); the exchange coupling is activated only momentarily for CNOT entanglement across the two rails at the appropriate time instances depicted sequentially in Fig.~\ref{fig:trainschedule}(b), and no vertical transport of spin qubits takes place.
\subsection{Syndrome-extraction shuttling schedule}\label{sec:schedule}
\begin{figure*}[!t]
    \centering
    \includegraphics[scale=0.815]{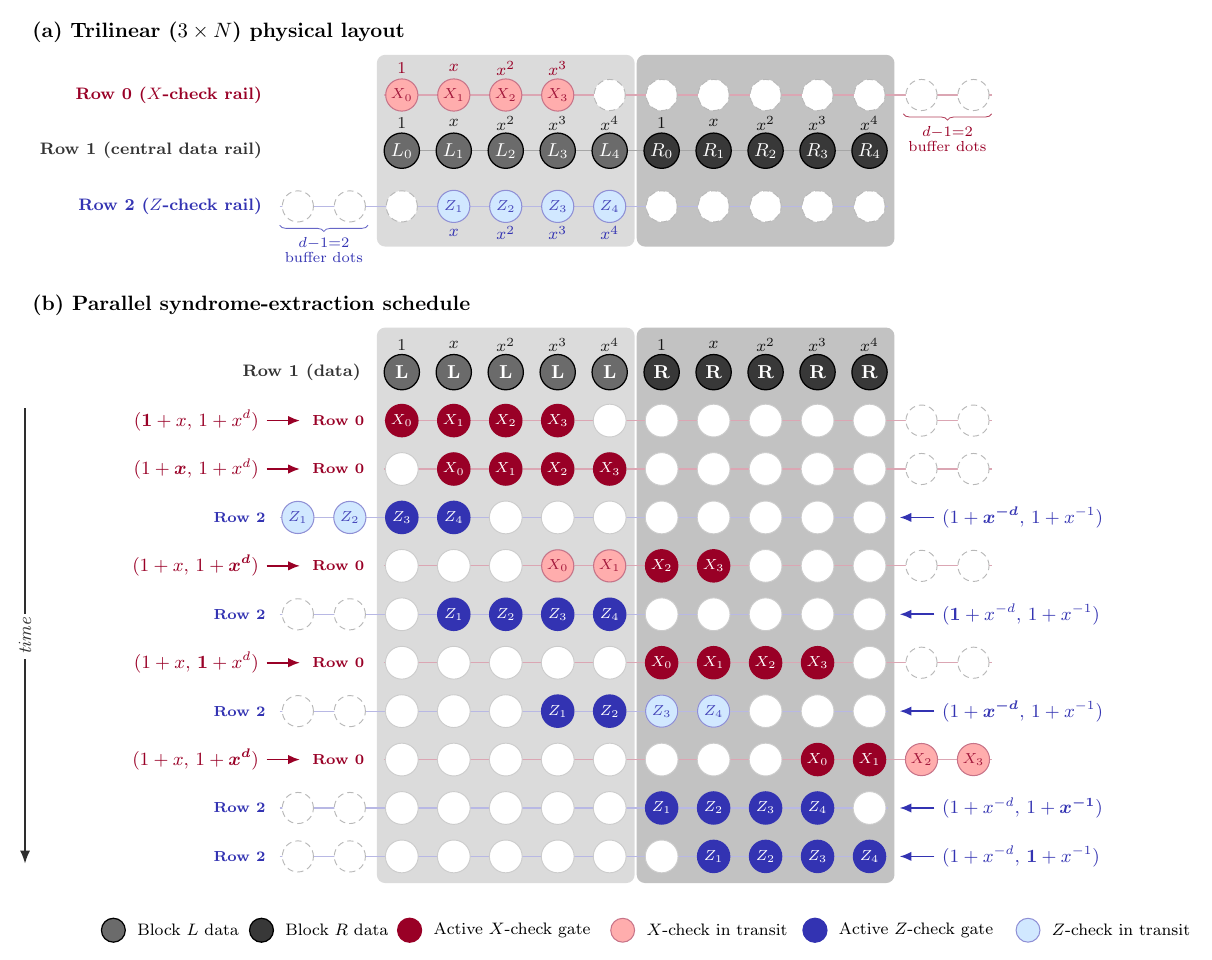}%
    \caption[Mapping of the {[[10,2,3]]} GB code onto a 3xN trilinear spin-qubit railway]{%
      Mapping of the $[[10,2,3]]$ GB code ($d=3$, $n=5$) onto a trilinear ($3\times N$) spin-qubit railway and its pipelined syndrome-extraction schedule.
      \textit{(a)~Physical layout:} Stationary data qubits occupy the central rail (Row~1, blocks $L$ and $R$), while the four $X$-check ancillae ($A_0^X\text{--}A_3^X$) occupy the upper outer rail (Row~0) and the four $Z$-check ancillae ($A_1^Z\text{--}A_4^Z$) occupy the lower outer rail (Row~2). Dedicated outer rails eliminate the empty gap $G$ and require only $d-1=2$ lateral buffer dots per side ($N=14$ total columns versus $24$ on $2\times N$).
      \textit{(b)~Parallel schedule:} Both outer rails sweep unidirectionally left-to-right across $N_{\mathrm{sh}}^{(3\times N)} = n+d = 8$ shuttling steps per round (versus $17$ on $2\times N$).%
    }
    \label{fig:trainschedule_3xN}
\end{figure*}
Syndrome extraction requires each ancilla qubit to travel horizontally along Row~1 (the shared ancilla shuttle rail of the $2\times N$ railway, located directly beneath the stationary data rail Row~0) to reach every data qubit it must entangle with. As the ancilla qubits must vacate their initial positions to allow the other check sub-block to sweep through, Row~1 must extend by $n+d-1$ auxiliary buffer dots on either side beyond the static $2n$-column home region (columns $0,\ldots,2n-1$, which permanently houses data blocks $L$ and $R$ on Row~0 as shown in Fig.~\ref{fig:trainschedule}(a)), providing the lateral span needed to execute the complete syndrome round.
\paragraph{Syndrome-extraction protocol.} A complete syndrome extraction round proceeds in 4 phases, following the left-to-right sweep direction depicted in Fig.~\ref{fig:trainschedule}(b). The specific interactions among the data and ancilla qubits at which the inter-railway coupling is activated are determined by the generator polynomials $a(x)$ and $b(x)$ of the GB code. Concretely, for $X$-checks ($H_1$) the left and right data blocks interact according to $a(x)=1+x$ and $b(x)=1+x^d$, whereas for $Z$-checks ($H_2$) they interact according to $b(x^{-1})=1+x^{-d}$ and $a(x^{-1})=1+x^{-1}$. In Fig.~\ref{fig:trainschedule}(b), an ancilla circle in solid dark color (dark red for $X$-checks or dark blue for $Z$-checks) indicates that the ancilla is actively performing a vertical CNOT or CZ gate with the stationary data qubit directly above it, whereas a light-shaded (pale red or pale blue) circle denotes an ancilla in transit with the cross-row coupling switched off (and white circles denote unoccupied dots). 
\begin{enumerate}[label=(\roman*)]
\item \textit{Data and check initialization}:  The L and R blocks are initialized differently for the CSS and XXZZ  GB codes.
For the CSS code, all data qubits are initialized in $\ket{0}$ for $Z$ memory and $\ket{+}$ for $X$ memory.
For the XXZZ GB code, the first and second $n$ data qubits are initialized in $\ket{0}$ and $\ket{+}$, respectively, for the $V$ memory, whereas for the $H$ memory in the XXZZ GB code, the first and second $n$ data qubits are initialized as $\ket{+}$ and $\ket{0}$, respectively. Starting from the leftmost buffer alignment (top row of Fig.~\ref{fig:trainschedule}(b)), both the X-type sub-block $\{A_0^X,\ldots,A_{n-2}^X\}$ and Z-type sub-block $\{A_1^Z,\ldots,A_{n-1}^Z\}$ are prepared in $\ket{+}$.
The inter-layer coupling is off during this step.
\item \textit{First left-to-right sweep --- block-$L$ $Z$-check} interactions. From the left buffer, the check array sweeps \emph{rightward} in increasing column index ($0 \to 2n-1$). At the alignments prescribed by $b(x^{-1})=1+x^{-d}$, the cross-row exchange coupling is activated and vertical bias-preserving CZ gates are executed between the active $Z$-check ancillae (dark blue circles in Fig.~\ref{fig:trainschedule}(b)) and the block-$L$ data qubits above them, while the $X$-check sub-block advances in transit (light red circles).
\item \textit{Central crossing and block-$R$ $X$-check} interactions. At the home alignment and after a one-column rightward shift (rows 4 and 5 of Fig.~\ref{fig:trainschedule}(b)), the gap site $G$ separates blocks $L$ and $R$. Continuing rightward across the final three alignments (rows 6--8 of Fig.~\ref{fig:trainschedule}(b)), the cross-row coupling is activated for the R-block qubits at the columns prescribed by the generator polynomial $b(x)=1+x^d$ via vertical CNOT gates with $\{A_0^X,\ldots,A_{n-2}^X\}$ (dark red circles), while the $Z$-check ancillae exit into the right buffer in transit (light blue circles).
\item \textit{Measurement, reset, and alternating return}. Because $X$-type checks act as CNOT controls from $\ket{+}$ and $Z$-type checks couple via CZ gates from $\ket{+}$, all check qubits undergo a Hadamard rotation and $Z$-basis projective readout to extract the syndrome, after which the subsequent round executes the exact time-reversed right-to-left sweep.
\end{enumerate}
Our positioning of check qubits  optimizes the total number of entanglement instances required for the code.
\begin{align}
\text{Number of shuttles per check qubit} &= 2n+2d+1 \\
&= d^2+2d+2 \label{eq:quadraticd}
\end{align}
The number of shuttles is quadratic over $d$, whereas the number of entanglement instances is a constant ($8$) as seen in  Fig.~\ref{fig:trainschedule}(b).
\paragraph{Trilinear ($3\times N$) parallel extension.} To halve this quadratic transport overhead while keeping all readout sensors on the outer perimeter~\cite{li2025trilinear}, we extend the embedding to a three-row trilinear ($3\times N$) railway, illustrated for the $[[10,2,3]]$ code in Fig.~\ref{fig:trainschedule_3xN}. As shown in the static layout of Fig.~\ref{fig:trainschedule_3xN}(a), the $2n$ stationary data qubits occupy the central rail (Row~1, home columns $0,\ldots,2n-1$), while the $n-1$ $X$-check ancillae $\{A_0^X,\ldots,A_{n-2}^X\}$ and $n-1$ $Z$-check ancillae $\{A_1^Z,\ldots,A_{n-1}^Z\}$ occupy dedicated upper (Row~0) and lower (Row~2) outer shuttle rails, respectively. Decoupling the two check sectors onto opposite sides of the data rail eliminates the empty gap site $G$ and shrinks the lateral buffer requirement from $n+d-1$ to $d-1$ dots per side. During each syndrome round [Fig.~\ref{fig:trainschedule_3xN}(b)], both outer check trains sweep unidirectionally in parallel across ten vertical entanglement instances, requiring
\begin{equation}\label{eq:shuttling_3xN}
  N_{\mathrm{sh}}^{(3\times N)} = n + d = \frac{1}{2}(d^2 + 2d + 1)
\end{equation}
shuttling steps per round, where $N_{\mathrm{sh}}^{(3\times N)}$ ($8$ steps versus $17$ at $d=3$) halves both the horizontal transport count and the associated data-qubit idling exposure relative to Eq.~\eqref{eq:quadraticd}.

\subsection{Hook-error suppression}\label{sec:hook_mapping}
Hook errors that lower the effective distance of the code can be avoided if we stick to the entanglement order of the physical qubits as L-R (left-right) \cite{Dastbasteh2025generalized}. More precisely, a hook error arises when a single fault on an ancilla qubit propagates via the CNOT sequence of a stabilizer measurement to a data-qubit error that is not correctable. For the connectivity-4 GB family, each X-type stabilizer involves exactly two data qubits from the
left sub-block and two from the right sub-block. This argument holds for the $Z$-type stabilizers as well. Dastbasteh et al.\cite{Dastbasteh2025generalized} proved that hook propagation is suppressed whenever the CNOT gates within each stabilizer are ordered strictly left-to-right, i.e., the qubit with the smaller physical index is always entangled before the one with the larger index. In the $2\times N$ railway, the natural shuttling sequence already respects this ordering as the ancilla qubits travel from left to right along its row, collecting parity bits in increasing column order, see Fig. \ref{fig:trainschedule}. Therefore, hook errors do not reduce the effective distance of the code provided the schedule does not reorder the entangling operations. 
\subsection{XXZZ variant}\label{sec:XXZZ_mapping}
The XXZZ variant of the GB code replaces the CSS check structure by applying a single-qubit Hadamard to every data qubit in the right
sub-block ($R_0,\ldots,R_{n-1}$). On the $2\times N$ railway the only hardware modification required is a change in the readout basis: right-sub-block ancilla are prepared in and measured in the $X$ basis instead of the $Z$ basis. The primary motivation for the XXZZ embedding is noise-bias compatibility. Spin-qubit devices subject to dominant dephasing noise (phase-flip
rate $p_Z\gg p_X$) benefit substantially from the XXZZ structure yielding an effective threshold that can exceed the CSS
threshold~\cite{bonilla2021xzzx,Etxezarreta2026leveraging, Moncy2026railway}. Coherent electron shuttling introduces predominantly dephasing-type errors via micromagnet gradient fluctuations, spin-orbit coupling, and charge noise~\cite{Bosco2023_shuttlingSOC,Ademi2025_shuttling,Moncy2026railway}, making the XXZZ variant the preferred choice for near-term spin-qubit implementations of the GB code.%
\section{Logical operators}
\label{sec:logicals}
\subsection{Pauli operators: IX, XI, ZI, IZ}
The connectivity-4 GB code with parameters $[[2n,2,d]]$ encodes two logical qubits. It is intuitively convenient to associate qubit~1 with the left block $\{L_0,\ldots,L_{n-1}\}$ and qubit~2 with the right block $\{R_0,\ldots,R_{n-1}\}$. However, the logical information is delocalized across the entire $2n$-qubit array.
We identify the four logical Pauli operators $\bar{X}_1$, $\bar{X}_2$,
$\bar{Z}_1$, and $\bar{Z}_2$ by exploiting the cyclic symmetry of the
parity-check matrices $H_1$ and $H_2$.
\begin{figure}[htbp]
    \includegraphics[width=\columnwidth]{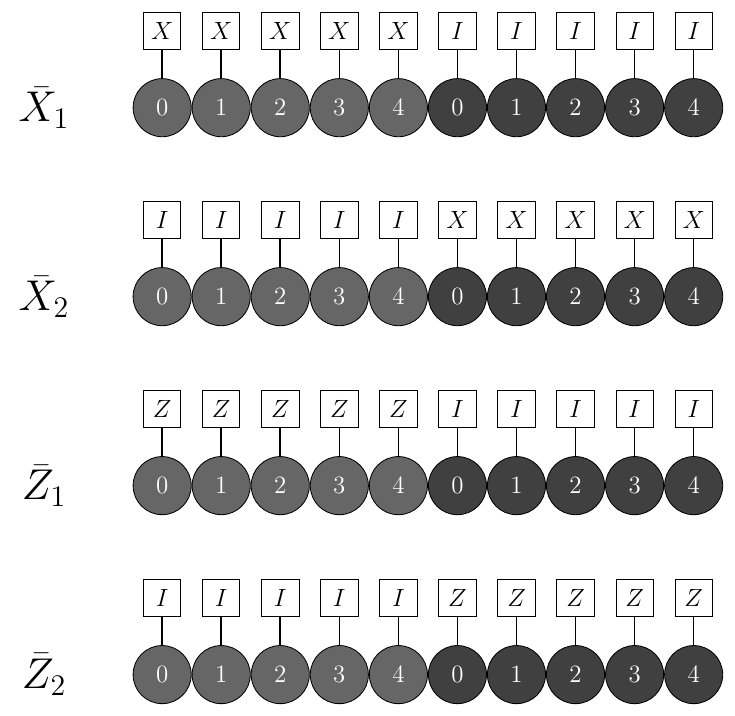}
    \caption[Logical Pauli representatives for the {[[10,2,3]]} GB code in the railway layout]{Logical Pauli representatives for the $[[10,2,3]]$ GB code in the railway layout. The $2n=10$ data qubits are arranged in two blocks of $n=5$. The darker circles (labelled $0$ to $4$) from the right block and the lighter circles from the left block. From top to bottom: $\bar{X}_1 = X^{\otimes 5}\otimes I^{\otimes 5}$ (operator $X$ on every left-block qubit, identity on right); $\bar{X}_2 = I^{\otimes 5}\otimes X^{\otimes 5}$; $\bar{Z}_1 = Z^{\otimes 5}\otimes I^{\otimes 5}$; $\bar{Z}_2 = I^{\otimes 5}\otimes Z^{\otimes 5}$. Each logical Pauli acts on one half of the data row and trivially on the other.}
    \label{fig:Paulis}
\end{figure}    
\paragraph{Logical $X$ operators.} The all-ones vector $\mathbf{1}_n\in\mathbb{F}_2^n$ lies in the kernel of every circulant matrix whose generator polynomial is divisible by $1+x$. 
Consequently, the weight-$n$ Pauli strings
\begin{equation}\label{eq:Xlogicals}
  \bar{X}_1 = X^{\otimes n}\otimes I^{\otimes n},\qquad
  \bar{X}_2 = I^{\otimes n}\otimes X^{\otimes n},
\end{equation}
both commute with every row of $H_1 = [G_{1+x}\mid G_{1+x^d}]$ and every row of $H_2 = [G_{1+x^{-d}}\mid G_{1+x^{-1}}]$, and therefore belong to the normaliser of the stabiliser group. They are not themselves stabilisers (no linear combination of rows of $H_1$ or $H_2$ yields the all-ones support on a single block), so they are genuine
logical $X$ operators.
\paragraph{Logical $Z$ operators.} 
An entirely analogous argument applies to the $Z$ case. The weight-$n$ strings
\begin{equation}\label{eq:Zlogicals}
  \bar{Z}_1 = Z^{\otimes n}\otimes I^{\otimes n},\qquad
  \bar{Z}_2 = I^{\otimes n}\otimes Z^{\otimes n},
\end{equation}
commute with all $X$-type stabilisers and with all $Z$-type stabilisers, while anti-commuting with $\bar{X}_1$ and $\bar{X}_2$, respectively, on each logical qubit. Together, it is easy to check that the four operators satisfy the Pauli algebra:
\begin{equation}\label{eq:pauli_algebra}
\{\bar{X}_j,\bar{Z}_j\} = 0, \qquad
\text{}\quad [\bar{X}_j,\bar{Z}_k] = 0 \quad (j\neq k),
\end{equation}
In this canonical basis, the minimum weight logical $X$ representatives are given by the polynomial pairs:
\begin{equation}\label{eq:canonical_X}
  \bar{X}_1 \equiv (u(x), v(x)), \qquad \bar{X}_2 \equiv (1, P_d(x)),
\end{equation}
where $P_d(x) = 1 + x + \dots + x^{d-1}$, and $u(x)$ and $v(x)$ are specific polynomials of weight $(d-1)/2$ and $(d+1)/2$, respectively.

\subsection{CNOT gate}\label{CNOT_gate}
 We analyze the realization of a CNOT gate operation between \textit{Logical qubit 1} (control) and \textit{Logical qubit 2} (target) for the GB code in $2\times N$ via physical data-qubit permutations.
A physical permutation $\mathcal{P}$ of data qubits acts as a $\overline{\mathrm{CNOT}}$ when its action is
formulated in the logical basis given by
\begin{equation}\label{eq:Xlogicals_1}
  \bar{X}_1 = X^{\otimes n}\otimes I^{\otimes n},\qquad
  \bar{X}_2 = X^{\otimes n}\otimes X^{\otimes n},
\end{equation}
\begin{equation}\label{eq:Zlogicals_1}
  \bar{Z}_1 = Z^{\otimes n}\otimes Z^{\otimes n},\qquad
  \bar{Z}_2 = I^{\otimes n}\otimes Z^{\otimes n}.
\end{equation}
An instance of such a permutation is given in \cite[Theorem IV.4.]{Dastbasteh2025generalized}.
\subsubsection{Permuting data qubits}
We show that a logical $\overline{\mathrm{CNOT}}$ with logical qubit~$1$ as control and logical qubit~$2$ as target is realised by a specific physical permutation of the $2n$ data qubits, where $n=(d^2+1)/2$ for odd distance~$d$. 
\begin{figure}[htbp]
  \centering
  \includegraphics[width=\columnwidth]{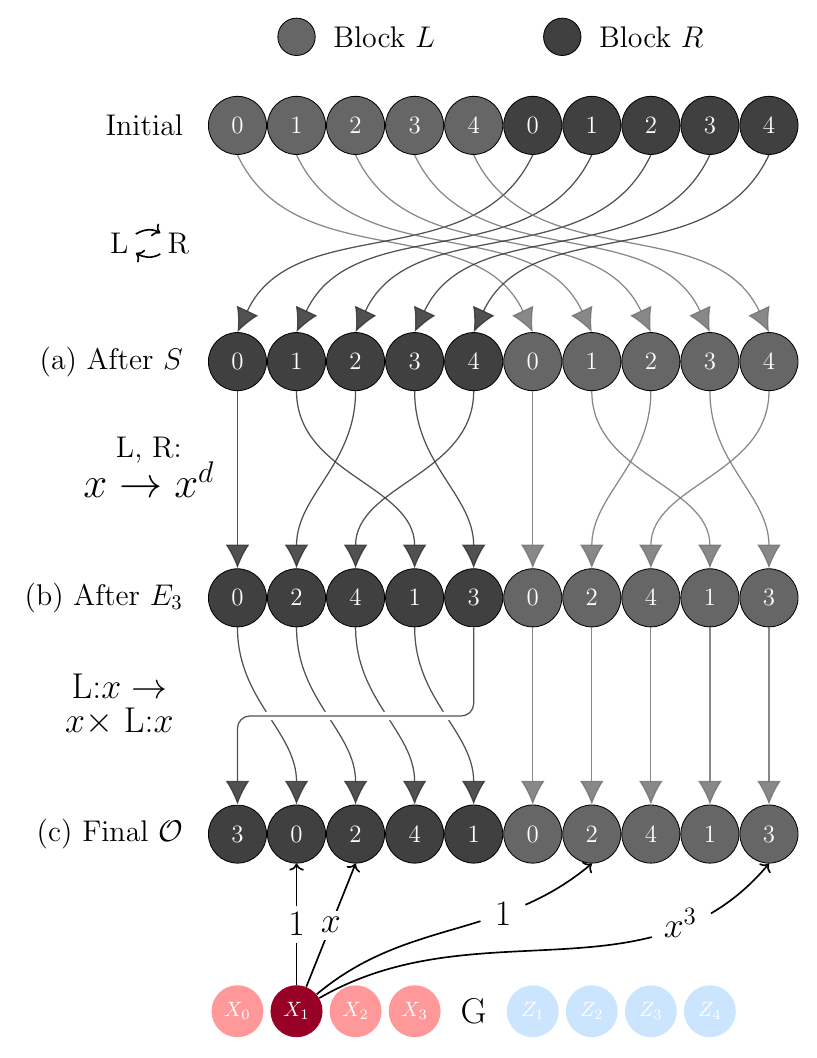}
  \caption[The three-step permutation protocol on the {[[10,2,3]]} GB code]{%
     The three-step permutation protocol:
    $\mathcal{P}=\Pi_{(1,0)}\circ E_3\circ S$ on the $[[10,2,3]]$ GB
    code ($d=3$, $n=5$). Each panel shows the full data row of the $2\times N$ railway:
    the left half (lighter circles, block~$L$) and right half (darker
    circles, block~$R$) share the same horizontal level, consistent
    with the layout of Figs.~\ref{fig:trainschedule} and~\ref{fig:Paulis}.
    The digit inside each circle is the qubit index.
    \textit{(i)}~$S$: arrows indicate that all block-$L$ qubits
    move to the right half and all block-$R$ qubits move to the left
    half.
    \textit{(ii)}~$E_3$: diagonal arrows show the within-half reordering
    $j\mapsto 3j\bmod 5$; the same permutation is applied independently
    in both halves.
    \textit{(iii)}~$\Pi_{(1,0)}$: the left half advances one site to the
    right, with the rightmost qubit wrapping to column~$0$
    (curved arrow); the right half is left untouched.
    The bottom panel is the final configuration $\mathcal{P}$,
    realising $\bar{X}_1\to\bar{X}_1\bar{X}_2$ and
    $\bar{Z}_2\to\bar{Z}_1\bar{Z}_2$.%
  }
  \label{fig:permsteps}
\end{figure}
\paragraph{Three-step permutation $\mathcal{P}$ protocol.} In the following, we define the three elementary operations for the $[[10,2,3]]$ code as  illustrated in Fig.~\ref{fig:permsteps}. 
\begin{enumerate}[label=(\roman*)]
  \item \textit{Block swap} $S$: exchanges the two blocks,
  \[
    S\colon (b,i)\;\longmapsto\;(\bar{b},\,i),
  \]
  where $\bar{L}=R$ and $\bar{R}=L$. In the data row, all qubits in the left half ($b=L$) move to the right half and vice versa, leaving every qubit index $i$ unchanged.
  \item \textit{Index multiplier} $E_d$: replaces every intra-block index by its product with $d$ modulo $n$,
  \[
    E_d\colon (b,i)\;\longmapsto\;(b,\,(d\cdot i)\bmod n).
  \]
  In the data row, qubits are reshuffled within each half independently
  according to the map $j\mapsto dj\bmod n$. The  arrows
  in Fig.~\ref{fig:permsteps} show the resulting trajectories.
   \item \textit{Cyclic shift} $\Pi_{(1,0)}$: Left Block $L$ advances one position while leaving right block $R$ fixed.
   \[
    \Pi_{(1,0)}\colon (b,i)\;\longmapsto\;(b,\,i+\delta_{b,L}\bmod n),
   \]
   where $\delta_{b,L}$ is the  Kronecker delta (i.e., $1$ if $b=L$ and $0$ if $b=R$). In the data row, every qubit in the left block moves one site to the right, with the rightmost qubit wrapping cyclically to position~$0$ (curved arrow in Fig.~\ref{fig:permsteps}); the right block is left untouched.
  \end{enumerate}
The logical CNOT is then the composition
\begin{equation}\label{eq:perm}
  \mathcal{P} \;=\; \Pi_{(1,0)}\circ E_d\circ S.
\end{equation}
Let's consider the logical target $\bar{X}_2 = (P_n(x), P_n(x))$ defined in Eq.~\eqref{eq:Xlogicals_1}, where
$P_n(x)=1+x+x^2+\cdots+x^{n-1}$.
Applying $\mathcal{P}$:
\begin{enumerate}
    \item $S \colon (P_n(x), P_n(x))\;\longmapsto\;(P_n(x), P_n(x))$
    \item $E_d \colon (P_n(x), P_n(x))\;\longmapsto\;(P_n(x^d), P_n(x^d))$
    \item $\Pi_{(1,0)}\colon (P_n(x^d), P_n(x^d))\;\longmapsto\;(xP_n(x^d), P_n(x^d))$
\end{enumerate}
This transformed operator is equivalent to $(P_n(x), P_n(x)) = \bar{X}_2$.  
Thus, $\bar{X}_2 \mapsto \bar{X}_2$. 
Next, consider the logical control $\bar{X}_1 = (P_n(x), 0)$. Applying the same sequence yields $(0, P_n(x))$, which is $\bar{X}_1\bar{X}_2$. 
Hence, $\bar{X}_1 \mapsto \bar{X}_1\bar{X}_2$.
An analogous derivation in the $Z$ sector confirms the full mapping:
\begin{align}
  \mathcal{P}:\quad
  \bar{X}_1 &\;\longmapsto\; \bar{X}_1\bar{X}_2, \label{eq:cnot_x1}\\
  \bar{Z}_1 &\;\longmapsto\; \bar{Z}_1, \label{eq:cnot_z1}\\
  \bar{X}_2 &\;\longmapsto\; \bar{X}_2, \label{eq:cnot_x2}\\
  \bar{Z}_2 &\;\longmapsto\; \bar{Z}_1\bar{Z}_2. \label{eq:cnot_z2}
\end{align}
It is important to note that under this transformation, the stabilizer space is mapped to itself and hence the code space does not change.
\paragraph{Concrete example: $[[10,2,3]]$ code.}
For $d=3$, $n=5$, the $2n=10$ data qubits are labeled $(L,0),\ldots,(L,4),(R,0),\ldots,(R,4)$. Applying Eq.~\eqref{eq:perm} gives the old-to-new assignment
\begin{equation}\label{eq:O_example}
\begin{split}
  \mathcal{P}\colon\;
  &\underbrace{(L,i)\longmapsto(R,3i\bmod 5)}_{\text{block } L\to\text{block } R}, \\
  &\underbrace{(R,i)\longmapsto(L,3i+1\bmod 5)}_{\text{block } R\to\text{block } L}.
\end{split}
\end{equation}
In physical qubit indices $0,\ldots,9$ (with $q_{bn+i}\equiv(b,i)$):
\begin{table}[ht!]
\centering
\caption[Old-to-new data-qubit assignment on the {[[10,2,3]]} GB code]{Old-to-new data-qubit assignment: $\mathcal{P}=\Pi_{(1,0)}\circ E_3\circ S$ on the $[[10,2,3]]$ GB code.
  Physical indices are $q_{bn+i}\equiv(b,i)$ with $n=5$.}
  \label{tab:perm}
\renewcommand{\arraystretch}{1.2}
\begin{tabular}{ccc}
\toprule
Original index & $(b,i)$ & New index $\mathcal{P}(b,i)$ \\
\midrule
0 & $(L,0)$ & $(R,0)\;\to 5$ \\
1 & $(L,1)$ & $(R,3)\;\to 8$ \\
2 & $(L,2)$ & $(R,1)\;\to 6$ \\
3 & $(L,3)$ & $(R,4)\;\to 9$ \\
4 & $(L,4)$ & $(R,2)\;\to 7$ \\
5 & $(R,0)$ & $(L,1)\;\to 1$ \\
6 & $(R,1)$ & $(L,4)\;\to 4$ \\
7 & $(R,2)$ & $(L,2)\;\to 2$ \\
8 & $(R,3)$ & $(L,0)\;\to 0$ \\
9 & $(R,4)$ & $(L,3)\;\to 3$ \\
\bottomrule
\end{tabular}
\end{table}
\begin{figure}[!t]
    \centering
    \includegraphics[width=\linewidth]{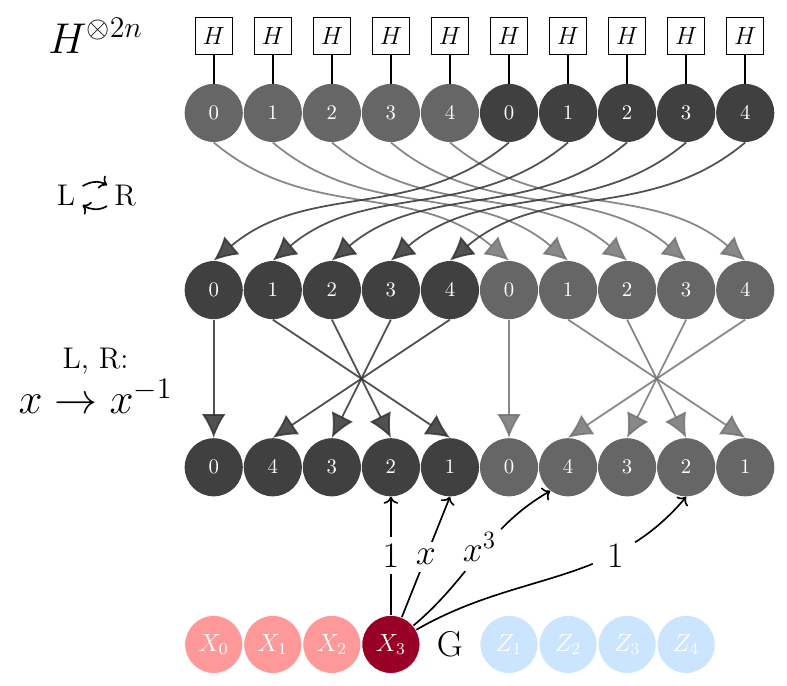}
    \caption[Logical Hadamard via transversal H and permutation]{Logical Hadamard $\overline{H_1H_2}$ via transversal $H^{\otimes 2n}$ followed by a
      data-qubit permutation, for the $[[10,2,3]]$ GB code ($d=3$, $n=5$). \textit{Top panel:} a transversal Hadamard $H^{\otimes 2n}$ is applied to all
      $2n=10$ data qubits simultaneously, exchanging the roles of the $X$- and
      $Z$-type stabilizers and swapping the left ($L$) and right ($R$) blocks. \textit{Middle panel:} intra-block reversal $x \mapsto x^{-1}$ is applied independently within each half. \textit{Bottom panel:} the ancilla connectivity after the composed
      operation, illustrated for check qubit $X_3$ which confirms that the
      stabilizers are preserved.}
    \label{fig:H}
\end{figure}
One can verify directly that this permutation induces the CNOT action of  Eqs.~\eqref{eq:cnot_x1}--\eqref{eq:cnot_z2}. Figure~\ref{fig:permsteps} illustrates $\mathcal{P}=\Pi_{(1,0)}\circ E_3\circ S$ for the $[[10,2,3]]$ code ($d=3$, $n=5$).
\paragraph{Physical implementation.}  Several shuttling implementations have been developed. While early pioneering experiments demonstrated long-range electron transport using surface acoustic waves (SAWs) \cite{Hermelin2011, McNeil2011}, recent focus in scalable silicon architectures has shifted to other methods. These include discrete bucket-brigade shuttling \cite{mills2019shuttling, Lin2026} and continuous conveyor-mode shuttling driven by traveling-wave potentials \cite{Seidler2022, desmet2024high, volmer2024mapping,Langrock2023blueprint, Nagai2025digital, Nagai2026smooth}.
In the $2\times N$ railway, all data qubits reside in a single 1D row \cite{Seidler2022}. As the electron shuttling protocol strictly preserves the spatial ordering of qubits in a 1D array~\cite{volmer2024mapping, struck2024spin, zwerver2023shuttling, mills2019shuttling}, any permutation that changes this relative ordering must be implemented using  nearest-neighbour SWAP gates (mediated by Heisenberg exchange interaction) \cite{kunne2023spinbus, yoneda2021coherent, ginzel2024scalable,Krzywda2025}. Step~(i), the block swap $S$, exchanges the left and right halves of the data row. Step~(ii), the index multiplier $E_d$, reorganizes the internal ordering of the qubits within each half. Step~(iii), the cyclic shift $\Pi_{(1,0)}$, shifts the left half cyclically, requiring the boundary qubit to pass through the rest of the block. Due to the fact that all three steps change the relative ordering, the full permutation $\mathcal{P}$ requires a deep circuit of physical SWAP operations. Therefore, the spatial permutation technique is very demanding at the operational level \cite{Sayginel2025autqec}. Indeed, it corresponds to a massive physical rearrangement of spin states that contributes heavily to the logical-gate error budget.
\subsection{H gate}
\label{h_gate}
We show that a logical Hadamard gate ($\overline{H_1 H_2}$) can be implemented by a physical Hadamard layer followed by a specific physical permutation.
The transversal Hadamard gate discussed here is based on the Hadamard fold-transversal scheme given in \cite{breuckmann2024fold}.
\begin{table*}[!t]
    \centering
    \caption[Tailored circuit-level noise model and experimental spin-qubit benchmarks]{(a)~Tailored circuit-level noise model for the proposed architecture based on semiconductor spin qubits, and (b)~state-of-the-art experimental fidelity, coherence, and noise-bias benchmarks across spin-qubit platforms.}
    \label{tab:noisemodel}
    {\small
    \renewcommand{\arraystretch}{1.22}
    \begin{tabular*}{\textwidth}{@{\extracolsep{\fill}}ccc@{\hspace{18pt}}ccccc}
        \toprule
        \multicolumn{3}{c}{\textbf{(a) Tailored circuit-level noise model}} & \multicolumn{5}{c}{\textbf{(b) Experimental spin-qubit benchmarks}} \\
        \cmidrule(r){1-3} \cmidrule(l){4-8}
        Error type & Error & Bias & Operation & SiMOS(n) & Si/SiGe(n) & Ge/SiGe(p) & SiMOS(p) \\
        \cmidrule(r){1-3} \cmidrule(l){4-8}
        Single-qubit gate & $\frac{p}{10}$ & Depolarizing & Init & $> 99\%$ \cite{Huang_spinHex} & -- & -- & -- \\
        CZ gate & $p$ & $\eta$ ($Z$ bias) & H & $99.9\%$ \cite{Stuyck_spinHex} & $99.7\%$ \cite{Philips_spinHex} & $99.97\%$ \cite{Wang_spinHex} & $99.5\%$ \cite{Bassi_spinHex} \\
        CNOT gate & $p$ & Depolarizing & CZ/CX & $> 98.4\%$ \cite{Tanttu_spinHex} & $> 99\%$ \cite{Xue_spinHex} & $99.3\%$ \cite{Wang_spinHex} & -- \cite{Geyer_spinHex} \\
        Idling & $\frac{p}{10}\times IF$ & $\eta$ ($Z$ bias) & Read & $99.2\%$ \cite{Oakes_spinHex} & $99\%$ \cite{Takeda_spinHex} & $90\%$ \cite{vanRiggelen_spinHex} & low \cite{Bassi_spinHex} \\
        Shuttling & $\frac{p}{10}$ & $\eta_s$ ($Z$ bias) & $T_1$ & $1\text{--}10^3\text{ ms}$ & $1\text{--}10^3\text{ ms}$ & $>1\text{ ms}$ \cite{Hendrickx_spinHex} & $>10\,\mu\text{s}$ \cite{Camenzind_spinHex} \\
        Measurement & $2p$ & Bit-flip error & $T_2^*$ & $10\text{--}10^2\,\mu\text{s}$ & $10\text{--}10^2\,\mu\text{s}$ & $<400\text{ ns}$ \cite{Hendrickx_spinHex} & $<200\text{ ns}$ \cite{Camenzind_spinHex} \\
        Initialization & $2p$ & Bit/Phase-flip error & Bias & $> 10$ & $> 10$ & $> 2500$ & $> 50$ \\
        \bottomrule
    \end{tabular*}}
\end{table*}
The steps to achieve logical Hadamard by transversal action of single qubit gates and permutation are as follows:
\paragraph{Three-step transversal Hadamard layer and permutation $\mathcal{Q}$ protocol.} In the following, we define the three elementary operations for a general odd-distance $[[2n,2,d]]$ GB code, as illustrated for the $[[10,2,3]]$ instance in Fig.~\ref{fig:H}. 
\begin{enumerate}
\item \textit{Transversal Hadamard layer}, $H^{\otimes 2n}$: We apply a transversal single-qubit Hadamard gate on all of the data qubits.
  \item \textit{Block swap} $S$: exchanges the two blocks,
  \[
    S\colon (b,i)\;\longmapsto\;(\bar{b},\,i),
  \]
  where $\bar{L}=R$ and $\bar{R}=L$. In the data row, all qubits in the left half ($b=L$) move to the right half and vice versa, leaving every qubit index $i$ unchanged.
  \item \textit{Index multiplier} $E_{-1}$ replaces every intra-block index by its product with $-1$ modulo $n$,
  \[
    E_{-1}\colon (b,i)\;\longmapsto\;(b,\,- i\bmod n).
  \]
\end{enumerate}
Under the composed operation $(E_{-1}\circ S)\circ H^{\otimes 2n}$, the $X$- and $Z$-type stabilizer generators are mapped onto each other ($H_1 \leftrightarrow H_2$), leaving the stabilizer group and code space invariant.
\subsection{Hardware considerations}
It is instructive to evaluate the physical cost of permuting the data qubits on the hardware. In a constrained geometry like the $2\times N$ spin-qubit railway, arbitrary qubit permutations must be decomposed into sequences of adjacent SWAP operations (e.g., via Heisenberg exchange).
Below, we quantify the physical SWAP overhead required to execute each elementary sub-permutation that comprises the logical CNOT and Hadamard gates on an $n$-length block:
\begin{align*}
& S&&: n^2\\
& E_d&&: \frac{(n-1)(n-2)}{2}\\
& \Pi_{(1,0)}&&: n-1\\
& E_{-1}&&: (n-1)(n-2)
\end{align*}
 As shown above, physically implementing either the logical CNOT or the Hadamard gate requires $\mathcal{O}(n^2)$ sequential SWAP operations on the data register. 
\subsection{Qubit re-labeling in software}
As these permutations preserve the stabilizer group, physical data movement can in principle be avoided by tracking qubit re-labeling classically in control software.

The permutation associated with the logical CNOT gate is given by Eq.~\eqref{eq:perm}, and can be achieved by re-labeling each data qubit $(b,i)$ with the new label $\mathcal{P}(b,i)$.
For the logical Hadamard gate, one physically applies the transversal single-qubit layer $H^{\otimes 2n}$ and then assigns the new label $(E_{-1}\circ S)(b,i)$ to each data qubit previously labeled as $(b,i)$, where $S$ and $E_{-1}$ are defined in Sec.~\ref{h_gate}.

As the stabilizer space is preserved in the permutations, re-labeling can be employed only for logical operations, but not for syndrome extraction.
Hence, the syndrome extraction protocols and shuttling schedule defined in Sec.~\ref{sec:schedule} need not be altered to suit the new labels.
\section{Numerical Simulation Setup and Noise Model}
\label{sec:sim}
To evaluate the performance of our mapping, we employ a hybrid biased-depolarizing circuit-level noise model tailored for two-level spin qubits, applied to both the CSS and XXZZ variants of the GB codes \cite{Tuckett2018ultrahigh, Tuckett2019tailoring, bonilla2021xzzx,Etxezarreta2026leveraging}. 
Syndrome data processing is carried out using the \textit{PyMatching} implementation of the minimum-weight perfect matching decoder \cite{decoders,pymatching}.
The noisy syndrome extraction circuits are constructed and sampled using the STIM software framework~\cite{Gidney2021stimfaststabilizer}. For the threshold calculations, we execute $3\times d$ measurement rounds, terminating the Monte Carlo sampling once either $10^6$ total shots are completed or $10^3$ logical errors are observed, whichever is reached first.
In our previous work \cite{Moncy2026railway}, we demonstrated that moving check qubits offers superior performance under biased shuttling noise compared to moving data qubits. Hence, our shuttling protocol focuses exclusively on the shuttling of check qubits. 
\begin{table*}[!t]
\centering
\caption[Threshold values of Generalized Bicycle codes on 2xN and 3xN spin-qubit railways]{Circuit-level pseudo-threshold values ($p_{\mathrm{th}}\times10^3$) of connectivity-4 Generalized Bicycle (GB) codes mapped onto the bilinear ($2\times N$, left panel) and trilinear ($3\times N$, right panel) spin-qubit railways up to code distance $d = 17$ ($3d$ syndrome rounds). Here $p_{\mathrm{th}}$ denotes the physical two-qubit gate error rate at the high-distance crossing $(d=15, 17)$. For each bias configuration, values are reported for the two complementary memory directions: $Z$ and $X$ memories for the Calderbank--Shor--Steane (CSS) GB code, and $V$ (vertical) and $H$ (horizontal) memories for the non-CSS XXZZ GB code. Both the idling/CZ noise bias ($\eta$) and the shuttling noise bias ($\eta_s$) are $Z$-biased. Cell shading encodes the bottleneck threshold $\min(p_{\mathrm{th}}^{V/Z}, p_{\mathrm{th}}^{H/X})$.}
\label{tab:combined_thresholds}
\vspace{0.2cm}
\begin{tikzpicture}[x=1cm, y=1cm, font=\small, line join=miter]
  \tikzset{tblborder/.style={draw=black, line width=0.45pt}}
  \filldraw[tblborder, fill=gray!22] (0.00,  0.00) rectangle (2.80, -0.58)
    node[midway] {\textbf{Parameters}};
  \filldraw[tblborder, fill=gray!22] (3.15,  0.00) rectangle (10.05, -0.58)
    node[midway] {\textbf{Bilinear Railway ($2\times N$)}};
  \filldraw[tblborder, fill=gray!22] (10.40, 0.00) rectangle (17.30, -0.58)
    node[midway] {\textbf{Trilinear Railway ($3\times N$)}};

  \filldraw[tblborder, fill=white] (0.00, -0.58) rectangle (1.75, -1.70)
    node[midway] {\textbf{Code}};
  \filldraw[tblborder, fill=white] (1.75, -0.58) rectangle (2.80, -1.70)
    node[midway] {$\bm{\eta}$};

  \foreach \xbase in {3.15, 10.40} {
    \filldraw[tblborder, fill=white] (\xbase+0.00, -0.58) rectangle (\xbase+2.30, -1.14)
      node[midway] {$\eta_s = 0.5$};
    \filldraw[tblborder, fill=white] (\xbase+2.30, -0.58) rectangle (\xbase+4.60, -1.14)
      node[midway] {$\eta_s = 10$};
    \filldraw[tblborder, fill=white] (\xbase+4.60, -0.58) rectangle (\xbase+6.90, -1.14)
      node[midway] {$\eta_s = 100$};
    \foreach \k in {0, 1, 2} {
      \pgfmathsetmacro{\xl}{\xbase + \k*2.30}
      \filldraw[tblborder, fill=white] (\xl,        -1.14) rectangle (\xl+1.15, -1.70)
        node[midway] {V/Z};
      \filldraw[tblborder, fill=white] (\xl+1.15,   -1.14) rectangle (\xl+2.30, -1.70)
        node[midway] {H/X};
    }
  }

  \newcommand{\drawpair}[6]{%
    \filldraw[tblborder, fill=soothinggreen!#4!soothingred] (#1,      #2) rectangle (#1+1.15, #3)
      node[midway] {#5};
    \filldraw[tblborder, fill=soothinggreen!#4!soothingred] (#1+1.15, #2) rectangle (#1+2.30, #3)
      node[midway] {#6};
  }

  \filldraw[tblborder, fill=white] (0.00, -1.84) rectangle (1.75, -3.52)
    node[midway] {GB CSS};
  \filldraw[tblborder, fill=white] (1.75, -1.84) rectangle (2.80, -2.40) node[midway] {$0.5$};
  \filldraw[tblborder, fill=white] (1.75, -2.40) rectangle (2.80, -2.96) node[midway] {$10$};
  \filldraw[tblborder, fill=white] (1.75, -2.96) rectangle (2.80, -3.52) node[midway] {$100$};

  \drawpair{3.15}{-1.84}{-2.40}{0}{$<2$}{$<2$}
  \drawpair{5.45}{-1.84}{-2.40}{0}{$<2$}{$<2$}
  \drawpair{7.75}{-1.84}{-2.40}{0}{$<2$}{$<2$}
  \drawpair{10.40}{-1.84}{-2.40}{0}{$<2$}{$<2$}
  \drawpair{12.70}{-1.84}{-2.40}{0}{$<2$}{$<2$}
  \drawpair{15.00}{-1.84}{-2.40}{0}{$2.4$}{$<2$}

  \drawpair{3.15}{-2.40}{-2.96}{0}{$<2$}{$<2$}
  \drawpair{5.45}{-2.40}{-2.96}{0}{$<2$}{$<2$}
  \drawpair{7.75}{-2.40}{-2.96}{0}{$2.6$}{$<2$}
  \drawpair{10.40}{-2.40}{-2.96}{0}{$<2$}{$<2$}
  \drawpair{12.70}{-2.40}{-2.96}{0}{$2.85$}{$<2$}
  \drawpair{15.00}{-2.40}{-2.96}{0}{$3.8$}{$<2$}

  \drawpair{3.15}{-2.96}{-3.52}{0}{$<2$}{$<2$}
  \drawpair{5.45}{-2.96}{-3.52}{0}{$2.35$}{$<2$}
  \drawpair{7.75}{-2.96}{-3.52}{0}{$3.3$}{$<2$}
  \drawpair{10.40}{-2.96}{-3.52}{0}{$<2$}{$<2$}
  \drawpair{12.70}{-2.96}{-3.52}{0}{$3.5$}{$<2$}
  \drawpair{15.00}{-2.96}{-3.52}{0}{$4.95$}{$<2$}

  \filldraw[tblborder, fill=white] (0.00, -3.66) rectangle (1.75, -5.34)
    node[midway] {GB XXZZ};
  \filldraw[tblborder, fill=white] (1.75, -3.66) rectangle (2.80, -4.22) node[midway] {$0.5$};
  \filldraw[tblborder, fill=white] (1.75, -4.22) rectangle (2.80, -4.78) node[midway] {$10$};
  \filldraw[tblborder, fill=white] (1.75, -4.78) rectangle (2.80, -5.34) node[midway] {$100$};

  \drawpair{3.15}{-3.66}{-4.22}{0}{$<2$}{$<2$}
  \drawpair{5.45}{-3.66}{-4.22}{0}{$<2$}{$<2$}
  \drawpair{7.75}{-3.66}{-4.22}{0}{$<2$}{$<2$}
  \drawpair{10.40}{-3.66}{-4.22}{0}{$<2$}{$<2$}
  \drawpair{12.70}{-3.66}{-4.22}{0}{$<2$}{$<2$}
  \drawpair{15.00}{-3.66}{-4.22}{50}{$2.3$}{$2.25$}

  \drawpair{3.15}{-4.22}{-4.78}{0}{$<2$}{$<2$}
  \drawpair{5.45}{-4.22}{-4.78}{0}{$<2$}{$<2$}
  \drawpair{7.75}{-4.22}{-4.78}{0}{$<2$}{$<2$}
  \drawpair{10.40}{-4.22}{-4.78}{0}{$<2$}{$<2$}
  \drawpair{12.70}{-4.22}{-4.78}{33}{$2.0$}{$2.55$}
  \drawpair{15.00}{-4.22}{-4.78}{77}{$2.65$}{$2.65$}

  \drawpair{3.15}{-4.78}{-5.34}{0}{$<2$}{$<2$}
  \drawpair{5.45}{-4.78}{-5.34}{0}{$<2$}{$<2$}
  \drawpair{7.75}{-4.78}{-5.34}{0}{$<2$}{$<2$}
  \drawpair{10.40}{-4.78}{-5.34}{0}{$<2$}{$<2$}
  \drawpair{12.70}{-4.78}{-5.34}{67}{$2.5$}{$2.5$}
  \drawpair{15.00}{-4.78}{-5.34}{90}{$3.45$}{$2.85$}
  \begin{scope}[shift={(3.05, -6.02)}]
    \begin{scope}
      \clip (0, 0) rectangle (11.20, 0.34);
      \foreach \i in {0,1,...,100} {
        \fill[soothinggreen!\i!soothingred] (\i*0.111, 0) rectangle (\i*0.111+0.12, 0.34);
      }
    \end{scope}
    \draw[tblborder] (0, 0) rectangle (11.20, 0.34);
    \node[anchor=north, font=\footnotesize] at (0.00,  -0.06) {$\leq 1.5$};
    \node[anchor=north, font=\footnotesize] at (5.60,  -0.06) {Bottleneck Pseudo-Threshold $\min(p_{\mathrm{th}}^{V/Z},p_{\mathrm{th}}^{H/X})$ at $d \leq 17$ ($p_{\mathrm{th}} \times 10^3$)};
    \node[anchor=north, font=\footnotesize] at (11.20, -0.06) {$\geq 3.0$};
  \end{scope}
\end{tikzpicture}
\end{table*}

The detailed breakdown of error types and their respective biases in our simulation is summarized in Table~\ref{tab:noisemodel}(a).  Here, $p$ denotes the base error probability of a two-qubit gate. To account for idle periods during the sequential shuttling schedule, we introduce an Idling Factor (IF), defined as:
\begin{equation}
IF = \frac{P_{\text{error}}(\text{the awaited event})}{P_{\text{error}}(\text{two-qubit gate operation})}
\end{equation}
where $P_{\text{error}}$ denotes the probability of error (PoE) associated with the respective physical operation. This definition assumes that in the low-error regimes considered ($p \ll 1$), error rates scale linearly with the duration of the physical operation. Consequently, the IF serves as a proportional weight for the idling error. In our model, the idling noise is assumed to be always Z biased, while shuttling has been studied under both X and Z biases. The CZ gates have been modeled as bias preserving. As shown in previous work \cite{Etxezarreta2026leveraging}, increasing the idling and CZ bias $\eta$ beyond $100$ has negligible impact to the threshold.
Table~\ref{tab:noisemodel}(b) summarizes state-of-the-art experimental  fidelity benchmarks, $T_1$ and $T_2$ times and  noise bias values across different semiconductor spin-qubit systems. This data highlights the specific error rates and biases characteristic of different material platforms and operational modes. As shown above, hole-spin architectures like Ge/SiGe(p) generally exhibit a more pronounced noise bias compared to electron-spin variants. This is intimately linked to the strong spin-orbit coupling inherent to hole spins \cite{Bosco2023_shuttlingSOC, Ademi2025_shuttling}.
\section{Results}
\label{sec:results}
In this section, we present the circuit-level performance of the connectivity-4 GB codes mapped onto both the bilinear ($2\times N$) and trilinear ($3\times N$) spin-qubit railways~\cite{Moncy2026railway, li2025trilinear}. We first analyze the pseudo-thresholds under different idling and shuttling noise biases for the CSS and non-CSS XXZZ variants up to code distance $d = 17$. We then evaluate the physical qubit footprints required to reach the Megaquop regime ($\sim 10^{-6}$ logical error rate per logical qubit per round) and contrast them with the rotated surface code.
\subsection{Error Thresholds}
\begin{figure*}[!t]
    \centering
    \includegraphics[width=\textwidth]{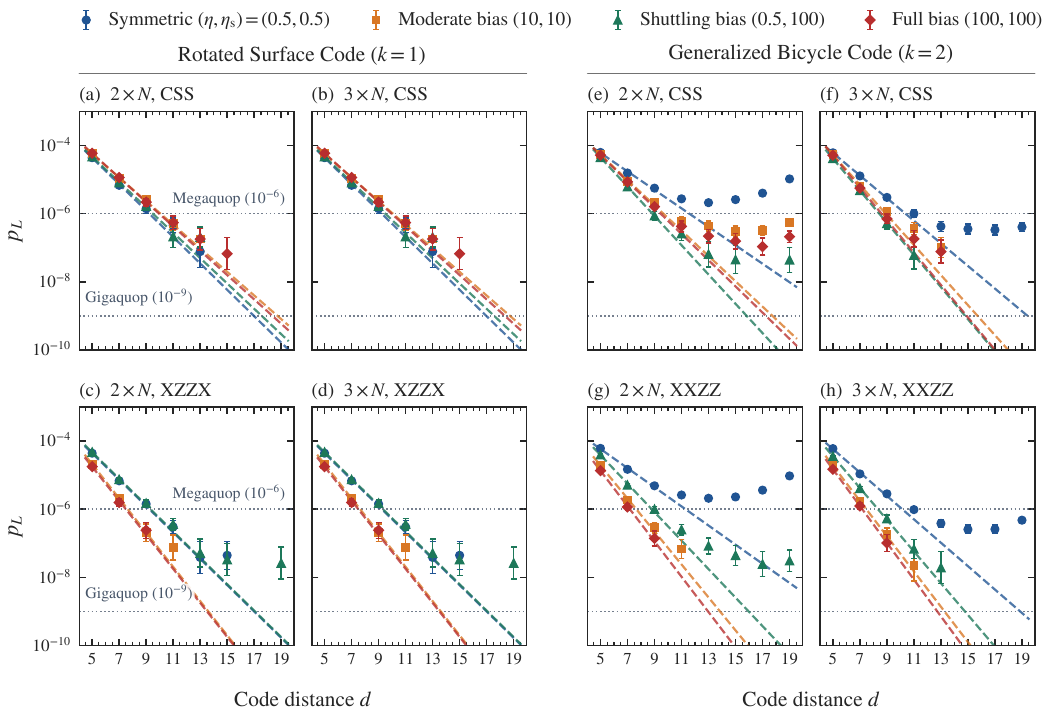}
    \caption[Logical error rate scaling and Megaquop footprints at p = 0.001]{Logical error rate per encoded logical qubit per syndrome round, $p_L$, as a function of odd code distance $d \in \{5, 7, 9, 11, 13, 15, 17, 19\}$ at base two-qubit gate error probability $p = 10^{-3}$. Panels~(a)--(d) show the rotated surface code (RSC, $k = 1$ logical qubit) in its CSS (panels~(a),(b)) and XZZX (panels~(c),(d)) variants on the bilinear ($2\times N$) and trilinear ($3\times N$) railways. Panels~(e)--(h) show the connectivity-4 Generalized Bicycle (GB) code ($k = 2$ logical qubits) in its CSS (panels~(e),(f)) and non-CSS XXZZ (panels~(g),(h)) variants. Dashed lines show log-linear extrapolations fitted over short distances $d \in \{5, 7, 9\}$, and horizontal dotted lines mark the Megaquop ($10^{-6}$) and Gigaquop ($10^{-9}$) targets.}
    \label{fig:footprint_curves}
\end{figure*}
Table~\ref{tab:combined_thresholds} 
summarizes the high-distance circuit-level pseudo-thresholds of the CSS and XXZZ GB codes up to $d = 17$ on the $2\times N$ and $3\times N$ railways. Because fault-tolerant memory operation is limited by the weaker logical observable, we characterize each configuration by the bottleneck pseudo-threshold 
\begin{equation}
  p_{\mathrm{th}} = \min\{p_{\mathrm{th}}^{V/Z},\, p_{\mathrm{th}}^{H/X}\},
  \label{eq:pth_min}
\end{equation}
where $p_{\mathrm{th}}^{V/Z}$ and $p_{\mathrm{th}}^{H/X}$ denote the crossing error rates at $(d=15,17)$ for the $Z$ and $X$ memories in the CSS GB code, and for the $V$ and $H$ memories in the XXZZ GB code, respectively. Simulations are carried out for idling and shuttling biases up to $\eta, \eta_s = 100$, beyond which threshold gains saturate~\cite{Moncy2026railway, Etxezarreta2026leveraging}.
Unlike architecture-agnostic noise models with static connectivity~\cite{Dastbasteh2025generalized}, the circuit-level pseudo-threshold on a linear railway recedes as the code distance grows. This behavior follows directly from the shuttling scaling of the non-local GB checks. On the $2\times N$ railway, both check sub-blocks share a single ancilla track and must sweep sequentially across the $2n$-column data row, requiring $\mathcal{O}(d^2)$ shuttling steps per syndrome round [Eq.~\eqref{eq:quadraticd}]. Instead, on the $3\times N$ railway, placing the stationary data row between two outer check rails allows the two check sub-blocks to sweep unidirectionally in parallel. Although the shuttling overhead remains $\mathcal{O}(d^2)$ due to the $\sim d^2/2$ check span of the polynomial $b(x) = 1 + x^d$, eliminating the sequential return pass halves the number of shuttling steps and associated idle intervals per round.
This factor-of-two reduction in transport overhead governs the qualitative contrast between the two panels of Table~\ref{tab:combined_thresholds}. On the $2\times N$ railway, accumulated shuttling and idling faults at $d \le 17$ push both the CSS and XXZZ bottleneck pseudo-thresholds below $2\times 10^{-3}$ even under strong bias. On the $3\times N$ railway, halving the shuttling trajectory prevents this transport-induced saturation at $d \le 17$, allowing the XXZZ code to sustain higher pseudo-thresholds (reaching $2.85\times 10^{-3}$ at $\eta=\eta_s=100$) as phase-flip bias increases. Moreover, in both architectures, the CSS GB code remains limited below $2\times 10^{-3}$ by its $X$ memory because phase-flip errors accumulate unmitigated along one check sector, whereas the XXZZ deformation balances both memory directions so that $p_{\mathrm{th}}^{V}$ and $p_{\mathrm{th}}^{H}$ improve together under $Z$-biased idling and shuttling noise~\cite{bonilla2021xzzx, Etxezarreta2026leveraging, Moncy2026railway}.
\subsection{Footprints}
To assess the hardware overhead under realistic operating conditions, we evaluate the physical qubit footprint $Q$, which is defined as the total active data and independent check qubits per block, $Q = N_{\text{data}} + N_{\text{anc}}$ (excluding empty buffer dots) required to reach the Megaquop regime ($\leq 10^{-6}$ logical error rate per logical qubit per syndrome round) up to $d = 19$ at $p = 10^{-3}$ (Fig.~\ref{fig:footprint_curves}). We compare the CSS and XZZX rotated surface codes (RSC, encoding $k = 1$ logical qubit with $Q = d^2 + (d^2 - 1) = 2d^2 - 1$)~\cite{Moncy2026railway} against the CSS and XXZZ GB codes (encoding $k = 2$ logical qubits with $Q = 2n + 2(n - 1) = 2d^2$) on both the $2\times N$ and $3\times N$ railways. Although a GB block houses two logical qubits, its logical error rate is normalized per encoded qubit for a one-to-one reliability comparison.
Three qualitative footprint trends in Fig.~\ref{fig:footprint_curves} can be understood directly from how shuttling scales with code distance in each code family and railway geometry. First, the RSC exhibits identical footprints on the $2\times N$ and $3\times N$ arrays across all bias regimes [panels~(a)--(d)], requiring $Q = 241$ ($d = 11$) for CSS and compressing from $Q = 241$ ($d = 11$) to $Q = 161$ ($d = 9$) under moderate and full bias for XZZX. Because RSC checks are geometrically local on the two-dimensional grid, folding the data qubits into a one-dimensional snake order allows both check sublattices to interleave along a single ancilla row and complete syndrome extraction in one unidirectional pass of $\mathcal{O}(d)$ shuttling steps~\cite{Moncy2026railway}. Splitting those checks across the upper and lower rails of a $3\times N$ array around the same central data snake leaves the $\mathcal{O}(d)$ travel span per check rail, the number of entangling gates, and the idling duration unchanged. Thus, unlike GB codes, the RSC already reaches its minimal shuttling overhead on a $2\times N$ railway and gains no footprint reduction from a third row.
Second, comparing CSS and XXZZ GB codes [panels~(e),(f) vs.\ (g),(h)] underscores the role of Clifford deformation.
Because shuttling and idling errors grow as $\mathcal{O}(d^2)$ per round, all railway GB curves eventually bend upward at large $d$. Under biased noise, this $\mathcal{O}(d^2)$ profile is dominated by phase-flip errors. Because these errors remain unmitigated along the CSS $X$ memory, all CSS curves bend upward much earlier ($d \geq 13$) and saturate above the Gigaquop ($10^{-9}$) line.
Conversely, the XXZZ deformation balances phase-flip errors across both memories, restoring exponential suppression across $d \leq 19$ down to the Gigaquop regime under moderate and full bias. We note that because each GB block encodes $k = 2$ logical qubits whereas each RSC block encodes $k = 1$, protecting two logical qubits with surface codes requires two separate RSC blocks ($2Q_{\mathrm{RSC}}$). Accounting for this encoding rate, the XXZZ GB code halves the physical qubit overhead relative to two RSC blocks under biased noise.
Third, contrasting the two railway geometries for the XXZZ GB code at $p = 0.001$ [Fig.~\ref{fig:footprint_curves}(c),(d),(g),(h)], the $2\times N$ and $3\times N$ railways converge to identical GB footprints whenever idling-plus-shuttling dephasing bias is present, while still differing under depolarizing and shuttling-only noise. Under symmetric noise at $p = 0.001$, cumulative $\mathcal{O}(d^2)$ transport errors on the $2\times N$ railway induce an error floor above $10^{-6}$ curving upward away from the dashed small-$d$ extrapolation in Fig.~\ref{fig:footprint_curves}(g), whereas the $3\times N$ railway suppresses this floor and reaches the Megaquop regime at $d = 11$ ($Q = 242$), matching a single RSC block ($Q = 241$). Under shuttling-only bias $(0.5, 100)$, the $3\times N$ XXZZ GB code already crosses $10^{-6}$ at $d = 9$, requiring fewer physical qubits in total ($162$ vs.\ $241$) than even a single XZZX RSC block. Once moderate $(10,10)$ or full $(100,100)$ bias is introduced at $p = 0.001$, however, dominant phase-flip errors are efficiently decoded by the XXZZ structure, leaving the logical error rate dominated by two-qubit gate and state-preparation and measurement errors, which are identical in both architectures. Because odd-distance GB blocks only admit discrete sizes $Q = 2d^2$, both railways cross the $10^{-6}$ target at the same odd distance ($d = 9$, $Q = 162$), matching the physical qubit count of a single RSC block ($Q = 161$, versus $2Q_{\mathrm{RSC}} = 322$ for two RSC blocks) while encoding twice as many logical qubits.
\section{Conclusion}
\label{sec:conclusion}
We compared the circuit-level performance of odd distance connectivity-4 GB codes with the rotated surface code across bilinear ($2\times N$) and trilinear ($3\times N$) spin-qubit railways and found that they give a similar Megaquop block footprint for a realistic physical error rate of $p=0.001$, thereby halving the physical-qubit overhead per encoded logical qubit.
Remarkably, the bias-tailored XXZZ GB code is able to leverage the biased noise on par with the XZZX rotated surface code, even though the circuit-level pseudo-threshold is lower for the former.
Simultaneously, however, the non-local circulant connectivity of the GB codes translates to quadratic, $\mathcal{O}(d^2)$ shuttling distances in the $2\times N$ array.
In contrast, in a non-circuit level analysis in an architecture-agnostic setup, the threshold obtained for the XXZZ GB code remained at a slightly higher and distance-independent value \cite{Dastbasteh2025generalized}.
As such, accumulating transport and idling dephasing over larger code distances governs the receding threshold on a single check track, which is a bottleneck directly alleviated on the $3\times N$ railway by parallelizing the two check sub-blocks across outer rails to halve the shuttling trajectory.
The double encoding rate of the GB code makes it a suitable candidate for implementing in $2\times N$ and $3\times N$ railways and possibly many more CMOS-compatible quantum-dot architectures.
Crucially, the logical Paulis, CNOT and Hadamard were given a fault-tolerant execution in these restricted architectures ($2\times N$ and $3\times N$ railways) through a combination of transversal single-qubit gates and data qubit permutations decomposed into $\mathcal{O}(n^2)$ nearest-neighbor exchange SWAPs.
The non-local interactions of GB codes are well suited to a linear architecture as we are able to use coherent shuttling to compensate for long-range parity checks.
From a broader perspective, we expect the GB code to have similar advantages in sparse two-dimensional spin-qubit architectures, by requiring minimal shuttling to account for the non-local interaction.
This will speed up the extraction cycles and minimize the shuttling and idling error that follows.
Because the GB code requires a constant, distance-independent number of entanglement instances ($8$ on $2\times N$ and $10$ on $3\times N$)
per syndrome extraction round, minimizing the idling and shuttling errors across multi-rail and two-dimensional semiconductor layouts should push the threshold to a higher value.
\FloatBarrier
\section*{Acknowledgments}
This work was supported by the Spanish Ministry of Economy and Competitiveness GEMMA project ``Generative AI and quantum approaches for advanced sensing and communications'' (Grant No. PID2025-169068NB-C33); and by the Basque Quantum (BasQ) strategy through the Decoders for quantum low-density parity-check codes (qLDPCDec) project.
\bibliography{references}
\end{document}